\documentclass[
    aps,
    prl,
    reprint,
    superscriptaddress,
    longbibliography,
    floatfix,
    nofootinbib
]{revtex4-2}

\usepackage{amsmath,amssymb,amsfonts}
\usepackage{bm}
\usepackage{mathtools}
\usepackage{braket}

\usepackage{graphicx}
\usepackage{booktabs}
\usepackage{xcolor}

\graphicspath{{figures/}}

\usepackage[colorlinks=true,citecolor=blue,linkcolor=magenta]{hyperref}

\AddToHook{env/thebibliography/begin}{\raggedright}
\begin{document}

\title{Classical Simulation of Quantum Annealing via Coherent Cores}

\author{Federico Tom\'as B. P\'erez}
\affiliation{Information Sciences, Los Alamos National Laboratory, Los Alamos, New Mexico 87545, USA}
\affiliation{IFLP - CONICET, Departamento de F\'isica, Facultad de Ciencias Exactas,
Universidad Nacional de La Plata, C.C. 67, 1900 La Plata, Argentina}

\author{Pablo Bermejo}
\affiliation{Donostia International Physics Center, Paseo Manuel de Lardizabal 4, E-20018 San Sebasti\'an, Spain}
\affiliation{Department of Applied Physics, University of the Basque Country (UPV/EHU), 20018 San Sebasti\'an, Spain}

\author{M. Cerezo}
\affiliation{Information Sciences, Los Alamos National Laboratory, Los Alamos, New Mexico 87545, USA}
\affiliation{Quantum Science Center, Oak Ridge, TN 37931, USA}

\begin{abstract}
We employ coherent-core simulation (CCS) to study the dynamics of disordered quantum Ising magnets realized on D-Wave's Advantage2 processor. The idea behind CCS is that predicting a physical quantity may only require retaining a subset of the quantum correlations generated during the evolution. Here, we investigate to what extent spin correlations can be recovered from the quantum dynamics of smaller regions of the lattice. At short annealing times, we reconstruct the correlators from independent simulations of overlapping regions by exploiting representations in which the correlations exhibit a more local structure. For a 64-spin lattice at annealing times of 2 and 7~ns, we obtain mean relative errors below $0.43\%$ with respect to high-bond-dimension matrix product state reference calculations performed on supercomputers. At longer annealing times, we find it beneficial to couple the regions through compressed quantum baths, obtaining mean relative errors between $1.05\%$ and $1.67\%$ across three lattices. Remarkably, all our simulations are performed on a laptop, with representative calculations taking less than 16 seconds at short annealing times and less than 36 minutes at longer times, recorded peak host memory usage below 500~MiB, and estimated speedups of up to 184-fold over previously reported tensor-network techniques. Across all five benchmarks and every disorder realization, our predictions are closer to the reference calculations than the measurements obtained with Advantage2. Our results establish CCS as a promising framework for simulating quantum annealing and highlight the importance of quantity-specific simulation techniques when assessing claims of quantum advantage.
\end{abstract}
\maketitle

\section{Introduction}

Quantum annealers provide a means of studying the dynamics of quantum many-body systems as they are driven across a phase transition~\cite{dziarmaga2005dynamics,dziarmaga2010dynamics,zurek2005dynamics,bando2020probing,king2022coherent,king2023quantum,luchnikov2026pushing, wiersema2026numerical}. Of particular interest are disordered and frustrated quantum magnets, where the competition between quantum fluctuations and frustrated interactions can give rise to correlations that are difficult to describe classically~\cite{fisher1995critical,rieger1996griffiths,guo1994quantum,young1996numerical,bernaschi2024quantum, wiersema2026numerical}. Indeed, quantum annealers have been employed to investigate a wide range of phenomena in quantum magnets, including the emergence of magnetic order, quantum critical dynamics, and the formation of topological defects~\cite{king2018observation,king2021quantum,bando2020probing,king2022coherent,king2023quantum,ali2024quantum,king2021qubit,nelson2022high,vuffray2022programmable,lopez2023kagome,lopez2023field,sathe2026classical}.

Recently, Ref.~\cite{king2025beyond} studied the dynamics of disordered transverse-field Ising models on D-Wave's superconducting quantum annealers. Therein, the authors estimated that reproducing the experimental results for the largest systems using matrix product states would require millions of years on the Frontier supercomputer, with memory and energy requirements far exceeding practical limits. Subsequent work showed that considerable improvements in the classical simulations could be attained by adapting the geometry of the tensor network to that of the underlying lattice~\cite{tindall2025dynamics} or by employing variational Monte Carlo techniques~\cite{mauron2025challenging, wiersema2026numerical}. These developments have prompted further investigations into the regimes in which classical simulations of quantum annealing remain accurate~\cite{nocera2025evaluating}.

While tensor-network approaches such as that of Ref.~\cite{tindall2025dynamics} exploit the structure of quantum correlations to compress the many-body wavefunction, the correlations that are difficult to represent need not be those that determine the physical quantities of interest. In particular, the experiments of Ref.~\cite{king2025beyond} probe the dynamics of quantum magnets through longitudinal spin correlations. Given the locality of the interactions, it is natural to investigate to what extent these correlations can be recovered from the quantum dynamics of small regions of the lattice. The question is then how to account for the influence of their surroundings and how to combine calculations on different regions to recover correlations throughout the entire system.

\begin{figure*}[t]
\centering
\includegraphics[width=\textwidth]{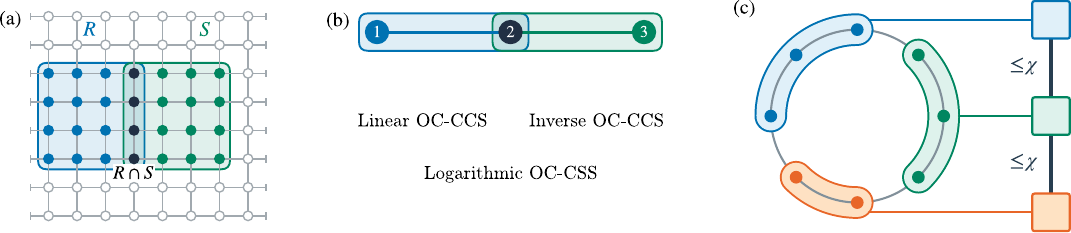}
\caption{\textbf{Coherent-core simulation of quantum annealing.} (a) In overlapping-core CCS (OC-CCS), we independently simulate the quantum dynamics of overlapping regions of the lattice. Shown are two coherent cores, $R$ and $S$, on a cylindrical lattice, with their intersection depicted in dark blue. (b) The correlations obtained from the individual cores are combined to reconstruct the correlation matrix of the entire system. While linear OC-CCS only accounts for correlations between spins that share a coherent core, the inverse and logarithmic techniques also allow us to reconstruct correlations between spins $1$ and $3$ through their common neighbor $2$. (c) In matrix-product-state CCS (MPS-CCS), we partition the lattice into disjoint coherent cores and retain quantum correlations between them throughout the evolution. Each core retains its full Hilbert space, while its bath is compressed using the virtual bonds of an MPS with maximum bond dimension $\chi$.}
\label{fig:cores}
\end{figure*}

Here we address this question using the coherent-core simulation (CCS) framework introduced in Ref.~\cite{bermejo2026coherent} and recently employed to calculate out-of-time-order correlators and simulate interacting fermionic dynamics~\cite{bermejo2026coherentotoc,bermejo2026coherentfermionic,cardenes2026classical}. The underlying idea of CCS is to retain the quantum dynamics within selected subsystems, termed coherent cores, while accounting for the influence of their baths at a lower computational cost. We consider two realizations of CCS (see Fig.~\ref{fig:cores}). In the first, we independently evolve overlapping coherent cores and reconstruct correlations throughout the lattice by exploiting the locality of certain matrix functions of the correlation matrix. A similar physical motivation underlies the approach independently developed in Ref.~\cite{rudolph2026exploiting}, which exploits spatial Markovianity. In the second, we partition the lattice into disjoint coherent cores and retain quantum correlations between them throughout the evolution using compressed quantum baths represented by a MPS.

We apply these approaches to the lattices studied in Ref.~\cite{king2025beyond}. At short annealing times, we achieve accuracies comparable to those of Ref.~\cite{tindall2025dynamics} in only seconds on a laptop, while at longer times, retaining quantum correlations between the cores allows us to surpass the accuracy of the previously reported tensor-network simulations. Remarkably, for every disorder realization across the lattices and annealing times considered, our laptop-based simulations are in better agreement with the high-bond-dimension matrix product state (MPS) reference calculations performed on the Summit and Frontier supercomputers~\cite{king2025beyond} than the measurements obtained with Advantage2 (ADV2).

\section{Coherent-core simulation for quantum annealing}
\label{sec:theory}
\begin{figure*}
    \centering
    \includegraphics[width=0.8\linewidth]{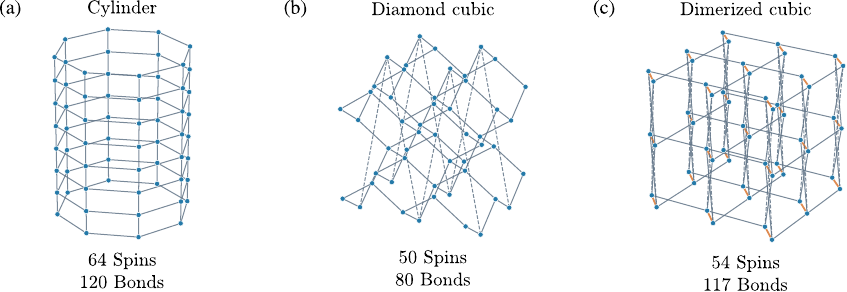}
    \caption{\textbf{Lattice geometries considered in this work.} (a) Cylindrical lattice comprising 64 spins and 120 bonds, with periodic boundary conditions along the circumference. (b) Diamond cubic lattice comprising 50 spins and 80 bonds. (c) Dimerized cubic lattice comprising 54 spins and 117 bonds, with orange lines denoting intra-dimer interactions. Dashed lines denote interactions across periodic boundaries. All three lattices correspond to the experimental benchmarks of Ref.~\cite{king2025beyond}.}
    \label{fig:topologies}
\end{figure*}

Here we consider the unitary quantum annealing dynamics of an $N$-spin disordered transverse-field Ising model on an interaction graph $G=(V,E)$. In particular, we consider the cylindrical, diamond cubic, and dimerized cubic lattices depicted in Fig.~\ref{fig:topologies}. We express the quantum annealing Hamiltonian in frequency units as
\begin{equation}
    \frac{H(t)}{h}
    =
    -\Gamma(t)\sum_{i\in V}X_i
    +
    B(t)\sum_{(i,j)\in E}J_{ij}Z_iZ_j.
    \label{eq:annealing_hamiltonian_frequency}
\end{equation}
The couplings $J_{ij}$ are fixed throughout a given disorder realization, while the transverse field $\Gamma(t)$ and the Ising interaction strength $B(t)$ vary according to the annealing schedule of Ref.~\cite{king2025beyond} (see Appendix~\ref{app:schedule}). We initialize the system in the ground state of $H(0)$ and simulate its unitary evolution up to a total annealing time $t_a$. Since the Hamiltonian is invariant under the global spin flip $\prod_{i\in V}X_i$, the evolution preserves the corresponding parity symmetry. Our goal is to compute the longitudinal spin correlation matrix at the end of the anneal, whose entries are
\begin{equation}
    C_{ij}(t_a)=\langle Z_i Z_j\rangle_{t_a}.
\end{equation}

Following the CCS framework of Ref.~\cite{bermejo2026coherent}, we identify subsystems of the lattice, which we refer to as coherent cores, within which we retain the full quantum dynamics. For a coherent core supported on a region $R\subseteq V$, we decompose the Hamiltonian as
\begin{equation}
    H(t)=H_R(t)+H_{\overline R}(t)+H_{R,\overline R}(t),
\end{equation}
where, $H_R(t)$ and $H_{\overline R}(t)$ contain the terms supported entirely within the core and its bath, respectively, while $H_{R,\overline R}(t)$ contains the interactions between them.

Since our quantity of interest is the full spin correlation matrix, rather than the expectation value of an observable supported on a particular region of the lattice, we consider a collection of coherent cores covering the system. We distinguish two constructions depending on whether the cores overlap or constitute a partition of the lattice (see Fig.~\ref{fig:cores}).

\subsection{CCS with overlapping coherent cores}
\label{subsubsec:oc_ccs}

We begin by considering a collection $\mathcal R_q$ of overlapping coherent cores of the lattice, each containing at most $q$ spins (see Fig.~\ref{fig:cores}(a)). We dub this method overlapping-core CCS (OC-CCS). Each region $R\in\mathcal R_q$ defines a Hilbert space of dimension $2^{|R|}$, while the remaining spins $\overline R=V\setminus R$ constitute its bath. By independently simulating the quantum dynamics of each core, we obtain a collection of local correlation matrices $C_R$ with entries
\begin{equation}
    [C_R]_{ij}=\langle Z_i Z_j\rangle_R,
    \qquad i,j\in R\,.
\end{equation}

Then, the simplest description of the bath consists of neglecting its interactions with the core, such that the evolution within $R$ is generated solely by $H_R(t)$. Since the coherent cores overlap, interactions neglected at the boundary of one core can be retained in the evolution of another. We will return to this point below. Alternatively, we can account for the influence of the bath by conditioning the state of the boundary spins on the configuration $\boldsymbol z$ of the coherent core in the computational basis. Neglecting interactions between bath spins, we approximate each boundary spin $b$ by the instantaneous ground state of
\begin{equation}
    \frac{H_b(\boldsymbol z,t)}{h}
    =
    -\Gamma(t)X_b
    +
    B(t)Z_b\sum_{i\in R}J_{ib}z_i,
\end{equation}
where $J_{ib}=0$ for noninteracting pairs. Projecting onto these conditional bath states yields an effective Hamiltonian that renormalizes the transverse fields acting on the boundary of the core and can induce effective interactions between core spins coupled to a common bath spin, without increasing the dimension of the core Hilbert space (see Appendix~\ref{app:conditional}).

Both descriptions of the bath yield a collection of local correlation matrices. The next step is to combine these matrices to reconstruct the correlation matrix $C$ of the entire system. To this end, we consider three reconstruction techniques.

\paragraph{Linear reconstruction.}

A natural approach to combining the local correlation matrices is to employ an inclusion--exclusion procedure, as in numerical linked-cluster expansions~\cite{rigol2006numerical,white2017quantum,wurtz2018cluster,gan2020numerical,richter2020quantum}, which has already proven useful in CCS of fermionic systems~\cite{bermejo2026coherentfermionic}. Let $\mathcal E_R$ denote the embedding of a matrix supported on $R$ into the space of $N\times N$ matrices, with zeros outside $R$. We associate with each region a weight $w_R$, recursively defined as
\begin{equation}
    w_R=1-
    \sum_{\substack{S\in\mathcal R_q\\R\subsetneq S}}
    w_S.
    \label{eq:oc_region_weights}
\end{equation}
For a collection of regions closed under nonempty intersections, these weights are the inclusion--exclusion coefficients of the maximal regions in $\mathcal R_q$. We then approximate the full correlation matrix as
\begin{equation}
    \widehat C_{\rm dir}
    =
    \sum_{R\in\mathcal R_q}
    w_R\mathcal E_R(C_R).
    \label{eq:direct_correlation_reconstruction}
\end{equation}
We refer to this approach as linear overlapping-core CCS (linear OC-CCS), which closely follows the numerical linked-cluster expansions employed in classical simulations of quantum quench  dynamics \cite{gan2020numerical,richter2020quantum}.
The construction of the regions and their weights for the different lattice geometries are detailed in Appendix \ref{app:implementation}.

However, by construction, the entries of $\widehat C_{\rm dir}$ vanish for pairs of spins that do not belong to a common core, irrespective of the correlations generated throughout the quantum dynamics.
To overcome this limitation, we extend the traditional inclusion--exclusion procedure to nonlinear representations of the correlation matrix.
The underlying idea is that certain matrix functions of $C$ can exhibit a more local structure than $C$ itself, allowing us to reconstruct correlations beyond the spatial support of the individual coherent cores.

\paragraph{Inverse reconstruction.}
\label{subsec:inverse_motivation}
Here our starting point is the realization that the inverse correlation matrix can exhibit a more local structure than the correlation matrix itself. To see this, consider two overlapping regions $A\cup S$ and $B\cup S$, with $A$, $B$ and $S$ disjoint. If the spins in $A$ and $B$ are conditionally independent given those in $S$, and their conditional means are linear in the spins in $S$, then
\begin{equation}
    C_{AB}=C_{AS}C_{SS}^{-1}C_{SB}.
    \label{eq:separator_completion}
\end{equation}
For a positive-definite correlation matrix on $A\cup S\cup B$, Eq.~\eqref{eq:separator_completion} is equivalent to $(C^{-1})_{AB}=0$ (see Appendix~\ref{app:oc_ccs}). Hence, correlations between $A$ and $B$ can be nonzero even when the corresponding entries of the inverse correlation matrix vanish. While this construction is exact for consistent covariance submatrices on a clique tree, here we employ it to combine the correlation matrices obtained from independently evolved coherent cores.

Indeed, motivated by this observation and by results on covariance matrix completion~\cite{dempster1972covariance,grone1984positive,loh2012structure,strang2018local}, we perform inclusion--exclusion at the level of the inverse correlation matrices,
\begin{equation}
    K=\sum_{R\in\mathcal R_q}w_R\mathcal E_R(C_R^{-1}).
    \label{eq:precision}
\end{equation}
We then invert $K$ and normalize the diagonal entries of the resulting matrix to unity, leading to 
\begin{align}
    M&=K^{-1},\qquad D=\operatorname{diag}(M),\\
    \widehat C_{\rm inv}&=D^{-1/2}MD^{-1/2}.
    \label{eq:normalized_reconstruction}
\end{align}
We refer to this approach as inverse OC-CCS. Note that the reconstruction requires both the local correlation matrices $C_R$ and the reconstructed matrix $K$ to be positive definite, with the latter condition not guaranteed by the inclusion--exclusion procedure.

\paragraph{Logarithmic reconstruction.}

To circumvent the possible loss of positive definiteness in inverse OC-CCS, we consider an alternative reconstruction based on the matrix logarithm. As with the inverse, the matrix logarithm can exhibit a more local structure than the correlation matrix itself. Indeed, writing $L_\star=\log C$, the expansion $C=\mathbb I+L_\star+L_\star^2/2+\cdots$ illustrates how a nonzero correlation $C_{ij}$ can arise even when $(L_\star)_{ij}=0$, through contributions involving intermediate spins~\cite{benzi2007decay}.

As such, we also perform inclusion--exclusion at the level of the matrix logarithms,
\begin{align}
    L&=\sum_{R\in\mathcal R_q}w_R\mathcal E_R(\log C_R),
    \qquad F=e^L,\\
    \widehat C_{\log}&=D_F^{-1/2}FD_F^{-1/2},
    \qquad D_F=\operatorname{diag}(F).
    \label{eq:log}
\end{align}
We refer to this approach as logarithmic OC-CCS. Provided that the local correlation matrices are positive definite, the matrix exponential and subsequent diagonal normalization guarantee that $\widehat C_{\log}$ is also positive definite. Further details on the relation between the inverse and logarithmic reconstructions are provided in Appendix~\ref{app:oc_ccs}.

\subsection{CCS with disjoint coherent cores}
\label{subsubsec:mps_ccs}

Next, rather than reconstructing correlations between coherent cores after their evolution, we can retain quantum correlations between them throughout the dynamics. To this end, we partition the lattice into an ordered collection of disjoint coherent cores $R_1,\ldots,R_L$ (Fig.~\ref{fig:cores}(c)). Each core retains its full Hilbert space, while its bath is described by the Schmidt spaces associated with bipartitions between the cores. Restricting the dimensions of these spaces to at most $\chi$, we represent the state of the system as a MPS~\cite{vidal2004efficient,daley2004time,schollwock2011density},
\begin{equation}
    \ket{\psi_\chi}
    =
    \sum_{s_1,\ldots,s_L}
    A^{[1]s_1}\cdots A^{[L]s_L}
    \ket{s_1,\ldots,s_L},
\end{equation}
where $s_\ell$ labels the $2^{|R_\ell|}$ basis states of the coherent core $R_\ell$. The number of complex amplitudes required to represent the state is thus bounded by $\chi^2\sum_\ell 2^{|R_\ell|}$. With this choice of coherent cores and description of their baths, we recover a blocked MPS representation of the many-body state~\cite{vidal2004efficient,daley2004time,schollwock2011density}, which we henceforth refer to as MPS-CCS.

From the perspective of CCS, the choice of partition determines which quantum correlations are subject to compression during the evolution. Indeed, a unitary acting entirely within a core $R_\ell$ can be absorbed into the tensor $A^{[\ell]}$ without modifying the Schmidt spectra across the MPS bonds. In contrast, interactions between different cores can increase the Schmidt ranks, requiring a subsequent compression of the baths.

For the Hamiltonian in Eq.~\eqref{eq:annealing_hamiltonian_frequency}, we exploit the commutativity of the longitudinal Ising interactions to reduce the number of compression steps. In particular, the evolution generated by a group of inter-core interactions sharing a common spin $i$ can be expressed as
\begin{equation}
    U_i=
    \sum_{\sigma=\pm1}
    \Pi_i^\sigma
    \bigotimes_{j\in\mathcal N_i}
    \exp(-i\sigma\vartheta_{ij}Z_j),
\end{equation}
where $\Pi_i^\sigma=(\mathbb I+\sigma Z_i)/2$, $\vartheta_{ij}=2\pi B J_{ij}\delta t$, $\delta t$ is the time step, and $\mathcal N_i$ denotes the spins coupled to $i$ within the group. As a sum of two product operators, $U_i$ admits an exact matrix product operator representation with bond dimension at most two~\cite{crosswhite2008finite,schollwock2011density}.  Applying the entire group thus increases the bond dimension of the MPS to at most $2\chi$, allowing us to account for several inter-core interactions before compressing the baths.

Finally, we compute the longitudinal spin correlations from the state at the end of the anneal,
\begin{equation}
    \widetilde C_{ij}
    =
    \bra{\psi_\chi}Z_iZ_j\ket{\psi_\chi}.
\end{equation}
Unlike in OC-CCS, all correlations are evaluated with respect to a common quantum state. Further details on the choice of coherent cores and the numerical implementation are provided in Appendix~\ref{app:implementation}.

\begin{figure*}[t]
    \centering
    \includegraphics[width=\textwidth]{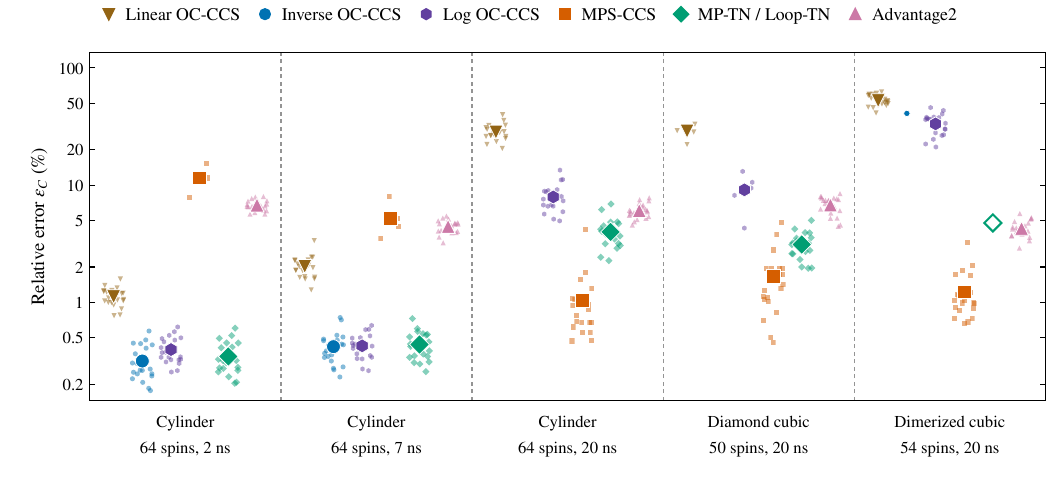}
\caption{\textbf{Accuracy of CCS for quantum annealing.} Relative error $\epsilon_C$ in the longitudinal spin correlations obtained with the four CCS techniques, the tensor-network simulations of Ref.~\cite{tindall2025dynamics}, and the experimental measurements on Advantage2, evaluated against the high-bond-dimension MPS reference calculations of Ref.~\cite{king2025beyond}. Small symbols denote individual disorder realizations, while large filled symbols denote their means (see Table~\ref{tab:benchmark_results}). At 20~ns, the inverse reconstruction yields a positive-definite matrix for only one disorder realization, shown without an ensemble average. The open diamond denotes the mean tensor-network error for the dimerized cubic lattice extracted from Fig.~3(c) of Ref.~\cite{tindall2025dynamics}.}
\label{fig:benchmark}
\end{figure*}

\section{Numerical results}
\label{sec:results}

\subsection{Benchmarking protocol}
\label{subsec:annealing_results}

We benchmark the four CCS techniques introduced above against the experimental measurements of Ref.~\cite{king2025beyond} obtained with D-Wave's ADV2 processor, as well as against the tensor-network simulations of Ref.~\cite{tindall2025dynamics}, which employ MPS message passing (MP-TN) for the cylindrical lattice and loop-corrected belief propagation (Loop-TN) for the three-dimensional lattices. We consider five benchmarks common to both works, comprising a 64-spin $8\times8$ cylinder at annealing times of 2, 7 and 20~ns, a 50-spin diamond cubic lattice and a 54-spin dimerized cubic lattice, the latter two at 20~ns. For each disorder realization, we compute all distinct longitudinal spin correlations $C_{ij}=\langle Z_iZ_j\rangle$ with $i<j$, amounting to 2016, 1225 and 1431 observables on the three lattices, respectively.

Following Refs.~\cite{king2025beyond,tindall2025dynamics}, we quantify the accuracy of the predicted correlations through the relative error
\begin{equation}
    \epsilon_C =
    \sqrt{\frac{\sum_{i<j}(C_{ij}-C_{ij}^{\mathrm{ref}})^2}
    {\sum_{i<j}(C_{ij}^{\mathrm{ref}})^2}},
    \label{eq:correlation_error}
\end{equation}
where $C_{ij}^{\rm ref}$ denotes the high-bond-dimension MPS result of Ref.~\cite{king2025beyond} for the same disorder realization (see Appendix~\ref{app:schedule}). Unless otherwise stated, we average $\epsilon_C$ over twenty disorder realizations per benchmark, using the same realizations for all three annealing times on the cylinder.

For each lattice geometry and annealing time, we use the same CCS techniques across all disorder realizations, with the choice of cores, bath descriptions and numerical parameters informed by the benchmarks considered here. Details of the numerical implementation and validation against exact simulations are provided in Appendices~\ref{app:implementation} and~\ref{app:results}.

\subsection{Short-time annealing with overlapping cores}

Figure~\ref{fig:benchmark} summarizes the performance of the four CCS techniques across the five benchmarks. We first consider the two shortest annealing times on the cylinder, for which independent simulations of small, overlapping coherent cores suffice to reconstruct all 2016 longitudinal spin correlations with subpercent accuracy.

\begin{figure*}[t]
    \centering
    \includegraphics[width=\textwidth]{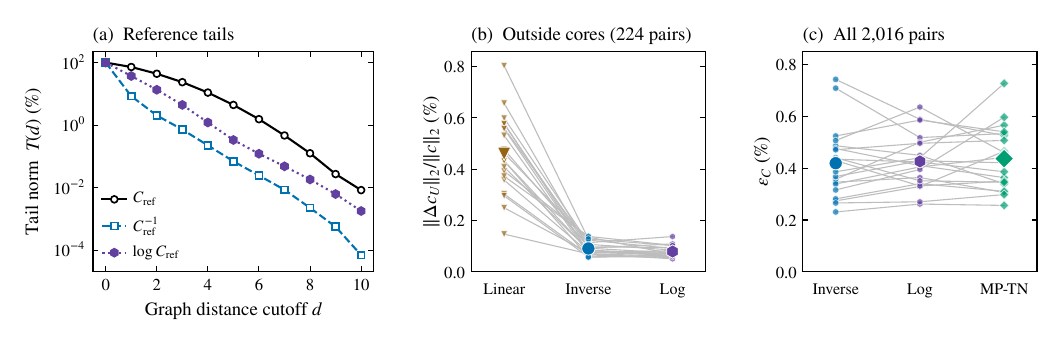}
\caption{\textbf{Spatial structure and reconstruction of spin correlations.} All panels correspond to the 64-spin cylinder at an annealing time of 7~ns. (a) Fraction $T(d)$ of the off-diagonal Frobenius norm of $C_{\rm ref}$, $C_{\rm ref}^{-1}$ and $\log C_{\rm ref}$ associated with spin pairs separated by a graph distance greater than $d$, averaged over twenty disorder realizations. (b) Contribution to the relative error from the 224 spin pairs that do not share a coherent core, normalized by the reference correlation norm over all 2016 pairs. (c) Relative error $\epsilon_C$ over all spin pairs for the inverse and logarithmic OC-CCS techniques and MP-TN~\cite{tindall2025dynamics}. In (b) and (c), lines connect results for the same disorder realization, and larger symbols denote means.}
    \label{fig:locality}
\end{figure*}

At 2~ns, using coherent cores containing at most 16 spins and neglecting their interactions with the bath, we obtain mean relative errors of $0.396\%$ and $0.316\%$ for the logarithmic and inverse reconstructions, respectively, compared to $0.346\%$ for MP-TN~\cite{tindall2025dynamics}. Remarkably, the inverse reconstruction yields smaller errors for all twenty disorder realizations, with a representative calculation requiring only 9 seconds on a laptop CPU.

At 7~ns, we increase the maximum core size to 20 spins and account for the influence of the bath through the conditional states of the boundary spins. While the linear reconstruction yields a mean relative error of $2.02\%$, the logarithmic and inverse reconstructions reduce this error to $0.426\%$ and $0.419\%$, respectively, without modifying the local quantum evolutions. Both improve upon the mean error of $0.437\%$ obtained with MP-TN~\cite{tindall2025dynamics}, with the inverse reconstruction requiring less than 16 seconds on a laptop for a representative disorder realization. The description of the bath is also important in this regime, as neglecting its interactions with the cores increases the mean error of the logarithmic reconstruction to $3.42\%$ (see Appendix~\ref{app:results}). Moreover, at both annealing times, the inverse and logarithmic reconstructions outperform ADV2 for every disorder realization.

\subsection{Spatial structure of the correlations}
\label{subsec:locality}

To understand the success of the nonlinear reconstructions, we examine the spatial structure of the correlation matrix for the cylinder at 7~ns. As shown in Fig.~\ref{fig:locality}(a), spin pairs separated by a graph distance greater than three account for $23.65\%$ of the off-diagonal Frobenius norm of $C_{\rm ref}$, compared to $4.42\%$ for $\log C_{\rm ref}$ and $0.72\%$ for $C_{\rm ref}^{-1}$. Both matrix functions thus exhibit a considerably more local structure than the correlation matrix itself, motivating their reconstruction from overlapping coherent cores.

Then, recall that the linear reconstruction predicts vanishing correlations between spins that do not belong to a common core. Denoting the set of such spin pairs by $U$, its complement by $\bar U$, and the vector of reference correlations by $\boldsymbol c$, we can express the relative error as
\begin{equation}
    \epsilon_{\rm dir}^2
    =
    \frac{\|\boldsymbol c_U\|_2^2}{\|\boldsymbol c\|_2^2}
    +
    \frac{\|(\widehat{\boldsymbol c}_{\rm dir}-\boldsymbol c)_{\bar U}\|_2^2}
         {\|\boldsymbol c\|_2^2}.
    \label{eq:uncovered}
\end{equation}
For the coherent cores considered here ($q=20$), there are 224 spin pairs that do not belong to a common core, imposing a lower bound of $0.460\%$ on the mean relative error of the linear reconstruction. Remarkably, both nonlinear reconstructions achieve mean errors below this bound, reducing the contribution from these pairs to $0.079\%$ and $0.091\%$ for the logarithmic and inverse reconstructions, respectively (see Fig.~\ref{fig:locality}(b)).

\subsection{Computational resources}
\begin{figure*}[t]
    \centering
    \includegraphics[width=\textwidth]{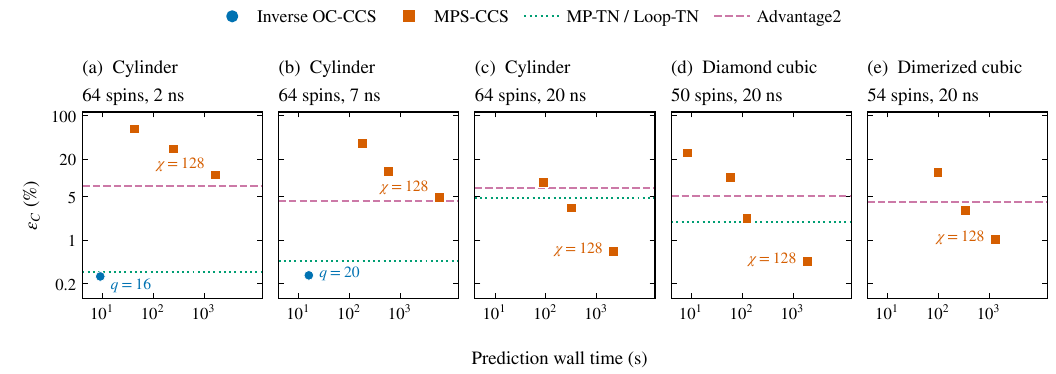}
    \caption{\textbf{Accuracy and computational cost of CCS.} Relative error $\epsilon_C$ as a function of the time required to compute all longitudinal spin correlations for a representative disorder realization of each benchmark. Circles denote inverse OC-CCS, while squares denote MPS-CCS with bond dimensions $\chi=32,64,128$ and, for the diamond cubic lattice, also $\chi=16$. Horizontal lines indicate the errors of ADV2 and the tensor-network simulations of Ref.~\cite{tindall2025dynamics} for the same disorder realization. Further details on the reported computational times are provided in Appendix~\ref{app:cost}.}
    \label{fig:wall}
\end{figure*}

Interestingly, the nonlinear reconstructions also improve the accuracy of correlations between spins that share a coherent core, reducing their contribution to the relative error from $1.96\%$ to $0.418\%$ and $0.408\%$ for the logarithmic and inverse reconstructions, respectively. Hence, combining the local correlation matrices in alternative representations not only recovers correlations beyond the cores but also improves the estimates of correlations within them. Notably, the resulting accuracy is comparable to that of MP-TN (Fig.~\ref{fig:locality}(c)). Further results on the refinement of the CCS techniques and the accuracy of individual spin correlations are provided in Appendices~\ref{app:results} and~\ref{app:triplet_slack}, respectively.

\subsection{Long-time annealing with disjoint coherent cores}

At longer annealing times, a more accurate description of the bath becomes necessary. At 20~ns, the accuracy of OC-CCS deteriorates across all three lattices, accompanied by increasingly pronounced violations of the conditions that correlation matrices of binary spins must satisfy (see Appendix~\ref{app:triplet_slack}). We thus retain quantum correlations between the coherent cores throughout the evolution using MPS-CCS. With a maximum bond dimension of $\chi=128$, MPS-CCS improves upon the logarithmic reconstruction for all disorder realizations for which both techniques were evaluated.

On the 64-spin cylinder, MPS-CCS achieves a mean relative error of $1.05\%$ over the twenty disorder realizations. For the nineteen realizations for which MP-TN results are available, the respective mean errors are $1.07\%$ and $3.98\%$, with MPS-CCS yielding smaller errors in eighteen of them.

Similarly, on the 50-spin diamond cubic lattice, MPS-CCS yields a mean relative error of $1.67\%$, compared to $3.11\%$ for Loop-TN~\cite{tindall2025dynamics}, improving upon the latter in eighteen of the twenty disorder realizations. On the 54-spin dimerized cubic lattice, we obtain a mean relative error of $1.23\%$, compared to $4.27\%$ for ADV2 and approximately $4.75\%$ for Loop-TN (see Appendix~\ref{app:cost}).

Remarkably, by employing OC-CCS at short annealing times and MPS-CCS at longer times, we obtain better agreement with the high-bond-dimension MPS reference calculations of Ref.~\cite{king2025beyond} than ADV2 for every disorder realization across all five benchmarks. While the reference calculations required supercomputing resources, all our predictions were obtained on a single laptop, as detailed in the following section.

As in previous applications of CCS~\cite{bermejo2026coherentotoc,bermejo2026coherent,bermejo2026coherentfermionic}, we deliberately restrict ourselves to modest computational resources to showcase the capabilities of the framework without resorting to high-performance computing (HPC). All calculations reported in Fig.~\ref{fig:wall} were performed on a single laptop equipped with an Intel Core Ultra 7 265H processor and an NVIDIA RTX 500 Ada Laptop GPU. Given the parallel nature of the overlapping-core calculations and the possibility of increasing the core sizes and bond dimensions, we expect that even modest HPC resources would allow us to further improve the speed and accuracy of our simulations, let alone the workstation-grade resources employed in Ref.~\cite{tindall2025dynamics} or the Summit and Frontier supercomputers employed in Ref.~\cite{king2025beyond}.

At 2~ns, evolving the coherent cores and reconstructing all 2016 longitudinal spin correlations through inverse OC-CCS takes only $9.01$~s on the CPU. At 7~ns, we distribute the calculations between the CPU and GPU, assigning cores containing at least 15 spins to the latter. The resulting calculation takes $15.72$~s, excluding the preparation of the coherent regions and GPU kernels.

At 20~ns, MPS-CCS with $\chi=128$ requires $35.6$, $31.6$ and $21.9$ minutes on the cylindrical, diamond cubic and dimerized cubic lattices, respectively, with peak host memory consumption below 350~MiB in all three cases. As shown in Fig.~\ref{fig:wall}, the bond dimension provides a means of balancing accuracy and computational cost. Further numerical results on the dependence of the accuracy on the core size and bond dimension are provided in Appendix~\ref{app:results}. Interestingly, at short annealing times, OC-CCS achieves considerably smaller errors than MPS-CCS at a fraction of the computational cost.

For comparison, Ref.~\cite{tindall2025dynamics} reports an evolution time of 53 minutes and an additional 7.3 seconds to evaluate a single spin correlator on the 50-spin diamond cubic lattice using a loop cutoff of $\ell_{\max}=6$. Even at this cutoff, for which the correlation error is considerably larger than that obtained with MPS-CCS, extrapolating the reported timings to the sequential evaluation of all 1225 correlations yields a sixfold speedup. Increasing the cutoff to $\ell_{\max}=11$, as employed in our accuracy comparisons, substantially increases both the number and the size of the tensor-network contractions. Accounting for this increase, we estimate a 184-fold speedup with MPS-CCS while attaining smaller correlation errors. Further details on the computational resources and timing estimates are provided in Appendix~\ref{app:cost}.

\section{Discussion and outlook}

One of the main observations of this work is that the spatial extent of the correlations generated during quantum annealing need not determine the size of the system whose quantum dynamics must be simulated to predict them. Indeed, at short annealing times, independently evolving overlapping coherent cores proves both more accurate and computationally less expensive than retaining quantum correlations throughout the lattice using MPS-CCS. Of course, at longer annealing times, the latter approach becomes advantageous, illustrating the importance of adapting the description of the bath to the physical quantities of interest and the dynamical regime under consideration.

An interesting aspect of the CCS techniques developed here is that we exploit not only the spatial structure of the Hamiltonian but also that of the quantities we wish to compute. In particular, we find that the information required to describe correlations between distant spins can be considerably more localized when expressed in terms of the inverse or the logarithm of the correlation matrix. While locality in these representations does not by itself guarantee the accuracy of the reconstruction, our results motivate the search for representations of physical quantities that are particularly amenable to CCS. It would be interesting to extend these ideas beyond two-point spin correlations to higher-order and dynamical correlation functions.

Finally, our results have implications for how we assess claims of quantum advantage in quantum annealing. Together with the results of Refs.~\cite{tindall2025dynamics,mauron2025challenging}, they illustrate how estimates of the classical resources required to reproduce quantum annealing experiments can change substantially as new simulation techniques are developed. Interestingly, the accuracies attained here using only a laptop suggest that there remains considerable room for improving classical simulations of quantum annealing before reaching the limits of available computational resources. 

\section*{Acknowledgments}

F.T.B.P. and M.C. were supported by the Quantum Science Center (QSC), a National Quantum Information Science Research Center of the U.S. Department of Energy (DOE).
M.C. also acknowledges support from the Laboratory Directed Research and Development (LDRD) program of Los Alamos National Laboratory (LANL) under project number 20260043DR.
The authors also acknowledge support from LANL's ASC Beyond Moore's Law project.
F.T.B.P. acknowledges support from CONICET of Argentina, work supported by CONICET PIP Grant No. 11220200101877CO.

\section*{Use of Artificial Intelligence}
The authors acknowledge the use of codex with ChatGPT Astra 6.2 and 6.3 for setting up the basic CCS pipeline and for exploring the different techniques, as well as for numerical verification and code optimization. In addition ChatGPT was also used for an initial draft of the manuscript.

\section*{Code and data availability}
Code and data can be made available upon reasonable request.

\bibliographystyle{apsrev4-2}
\bibliography{quantum}

\clearpage
\onecolumngrid
\appendix
\setcounter{secnumdepth}{2}

\section{Annealing schedules and benchmark instances}
\label{app:schedule}

We use the disorder realizations and the corrected ADV1 model schedule released with the experimental data of \cite{king2025beyonddata}. The designation ADV1 refers here to the model schedule, whereas the experimental measurements considered in this work were obtained with ADV2. The couplings $J_{ij}$ are real and dimensionless, and each undirected edge enters the Hamiltonian once. Writing the Hamiltonian in frequency units as in Eq.~\eqref{eq:annealing_hamiltonian_frequency}, we evaluate $\Gamma$ and $B$ by linear interpolation at the midpoint of each integration interval in reduced time $s=t/t_a$. Their initial values are $(\Gamma,B)=(5.596,0.113)$~GHz. With $\delta t$ expressed in ns and the convention $\exp(-i\theta P)$ for a Pauli operator $P$, the rotation angle is $-\pi\Gamma\delta t$ for each transverse half step and $2\pi B J_{ij}\delta t$ for each longitudinal interaction.

The 64-spin cylinder has 64 circumferential bonds and 56 axial bonds, with periodic boundaries around the circumference and open ends. The diamond cubic and dimerized cubic lattices comprise 50 spins coupled by 80 bonds and 54 spins coupled by 117 bonds, respectively. The embedding of the dimerized cubic lattice is described in Appendix~\ref{app:implementation}.

We retain the physical spin labels of the published instances and order all pairs $i<j$ lexicographically. We label the twenty disorder realizations by integers from 0 to 19. For the published Loop-TN predictions on the diamond cubic lattice, file number $s_{\rm dis}+1$ corresponds to realization $s_{\rm dis}$ in our convention. We verified this correspondence using the coupling lists and the associated reference and experimental correlations.

The MPS reference employed in the main text has bond dimension $\chi_{\rm ref}=1024$ for the cylinder at 2 and 7~ns and for the diamond cubic lattice at 20~ns. For the cylinder and the dimerized cubic lattice at 20~ns we use $\chi_{\rm ref}=724$. We examine the effect of reducing the reference bond dimension in Appendix~\ref{app:reference_rank}. Each disorder realization carries equal weight in the averages.

We exclude the 7~ns diamond cubic benchmark from the quantitative comparisons because the authors of ~\cite{king2025beyonddata} identified the corresponding MPS reference correlations as unconverged and withdrew them.
\section{Conditional projection of the bath}
\label{app:conditional}

Here we describe how to account for the response of the boundary spins without increasing the dimension of the Hilbert space in which we simulate the dynamics of the coherent core. The idea is to associate a different quantum state of the bath with each computational basis state of the core.

Let $\ket{\boldsymbol{z}}$, with $\boldsymbol{z}\in\{-1,+1\}^{|R|}$, denote a computational basis state of the core $R$. For a given configuration $\boldsymbol{z}$, a boundary spin $b$ experiences an effective longitudinal field determined by the core spins to which it couples. Its Hamiltonian is thus given by
\begin{equation}
    \frac{H_b(\boldsymbol{z},t)}{h}
    =
    -\Gamma(t)X_b
    +
    f_b(\boldsymbol{z},t)Z_b,
    \label{eq:conditional_bath_hamiltonian}
\end{equation}
where
\begin{equation}
    f_b(\boldsymbol{z},t)
    =
    B(t)
    \sum_{\substack{i\in R\\(i,b)\in E}}
    J_{ib}z_i.
\end{equation}

Neglecting interactions between bath spins, we approximate the state of the boundary for each configuration $\boldsymbol{z}$ by a product of instantaneous ground states,
\begin{equation}
    \ket{g_{\partial R}(\boldsymbol{z},t)}
    =
    \bigotimes_{b\in\partial R}
    \ket{g_b(\boldsymbol{z},t)},
\end{equation}
where $\partial R$ denotes the set of bath spins directly coupled to the core and $\ket{g_b(\boldsymbol{z},t)}$ is the normalized ground state of $H_b(\boldsymbol{z},t)$. We can then associate each basis state of the core with a state of the joint core and boundary system through the isometry
\begin{equation}
    W_R(t)\ket{\boldsymbol{z}}
    =
    \ket{\boldsymbol{z}}
    \otimes
    \ket{g_{\partial R}(\boldsymbol{z},t)},
    \label{eq:conditional_bath_embedding}
\end{equation}
which satisfies $W_R^\dagger(t)W_R(t)=\mathbb{I}_R$. Note that although the conditional bath states are product states, a superposition of the states in Eq.~\eqref{eq:conditional_bath_embedding} can exhibit entanglement between the core and its bath. Importantly, describing such a superposition still requires only $2^{|R|}$ amplitudes.

Writing the state of the joint system as $W_R(t)\ket{\psi_R(t)}$ and projecting the Schr\"odinger equation onto the subspace defined by $W_R(t)$, we obtain an effective Hamiltonian acting on the coherent core,
\begin{equation}
    H_R^{\mathrm{eff}}(t)
    =
    W_R^\dagger(t)H^{\mathrm{loc}}_R(t)W_R(t)
    -
    i\hbar W_R^\dagger(t)\dot{W}_R(t),
    \label{eq:effective_core_hamiltonian}
\end{equation}
where $H^{\mathrm{loc}}_R(t)$ contains the interactions within the core, its interactions with the boundary spins, and the transverse fields acting on both. The second term in Eq.~\eqref{eq:effective_core_hamiltonian} arises from the time dependence of the conditional bath states. Since different computational basis states of the core are orthogonal, $W_R^\dagger\dot W_R$ is diagonal. Whenever the conditional ground states are nondegenerate, we can choose them to be real and smooth in time, in which case their normalization implies that the diagonal entries also vanish.

To obtain the matrix elements of the effective Hamiltonian, we introduce
\begin{align}
    \omega_b(\boldsymbol{z},t)
    =
    \sqrt{\Gamma(t)^2+f_b(\boldsymbol{z},t)^2},\qquad
    \theta_b(\boldsymbol{z},t)
    =
    \operatorname{atan2}\left(
        f_b(\boldsymbol{z},t),\Gamma(t)
    \right),
\end{align}
such that $-h\omega_b(\boldsymbol{z},t)$ is the ground-state energy of boundary spin $b$ and $\theta_b(\boldsymbol{z},t)$ characterizes the orientation of its ground state. The diagonal matrix elements of the effective Hamiltonian are then given by the Ising interaction energies within the core and the ground-state energies of the boundary spins,
\begin{align}
    \frac{
        \bra{\boldsymbol{z}}
        H_R^{\mathrm{eff}}(t)
        \ket{\boldsymbol{z}}
    }{h}
    &=
    B(t)
    \sum_{\substack{(i,j)\in E\\i,j\in R}}
    J_{ij}z_i z_j-
    \sum_{b\in\partial R}
    \omega_b(\boldsymbol{z},t).
    \label{eq:effective_diagonal}
\end{align}

On the other hand, the off-diagonal matrix elements arise from the transverse fields acting on the core spins. Let $\boldsymbol{z}^{(i)}$ denote the configuration obtained by flipping spin $i$ in $\boldsymbol{z}$, and define
\begin{equation}
    \Delta_i\theta_b =
    \theta_b(\boldsymbol{z}^{(i)},t)-\theta_b(\boldsymbol{z},t).
\end{equation}
Since the configurations $\boldsymbol{z}$ and $\boldsymbol{z}^{(i)}$ are associated with different bath states, the spin-flip amplitude is modified by their overlap. We thus obtain
\begin{equation}
    \frac{\bra{\boldsymbol{z}^{(i)}} H_R^{\mathrm{eff}}(t) \ket{\boldsymbol{z}}}{h}
    = -\Gamma(t)
    \prod_{b\in\partial R}
    \cos\left(\frac{\Delta_i\theta_b}{2}\right).
    \label{eq:effective_offdiagonal}
\end{equation}

We can readily understand the physical effect of this description of the bath. When a boundary spin is coupled to a single core spin $i$, its ground-state energy is independent of the configuration of the core. Its only effect on the core dynamics is thus to renormalize the transverse field acting on spin $i$ by a factor $\Gamma/\sqrt{\Gamma^2+B^2J_{ib}^2}$, whenever the denominator is nonzero. When a boundary spin is coupled to several core spins, its ground-state energy can also depend on their relative orientations, giving rise to effective interactions between them. Hence, this construction accounts for both the suppression of spin flips and bath-mediated interactions without explicitly evolving the boundary spins. The approximation consists of neglecting excitations of the bath and assuming that its response depends only on the instantaneous configuration of the core.

Finally, since the longitudinal spin operators are diagonal in the computational basis, we have $W_R^\dagger(t)Z_iZ_jW_R(t)=Z_iZ_j$ for $i,j\in R$. We can thus evaluate the longitudinal spin correlations directly from the state evolved under the effective Hamiltonian.

\section{Matrix reconstruction and its exact limit}
\label{app:oc_ccs}

\subsection{Conditional dependence and inverse reconstruction}
\label{app:markov_reconstruction}

Consider two overlapping coherent cores $A\cup S$ and $B\cup S$, where $A$, $B$ and $S$ are disjoint. We wish to understand under which conditions the correlations between the spins in $A$ and $B$ can be recovered from their correlations with the spins in the common region $S$. To this end, consider a spin-flip-symmetric distribution of binary spins and define the conditional mean spins
\begin{equation}
    \boldsymbol f_A(\boldsymbol z_S)
    =
    \mathbb E[\boldsymbol z_A\mid\boldsymbol z_S],
\end{equation}
and similarly for $B$. Assuming that $C_{SS}$ is invertible, we can express each conditional mean as the sum of its best linear approximation in the mean-square sense and a residual,
\begin{equation}
    \boldsymbol f_A(\boldsymbol z_S)
    =
    C_{AS}C_{SS}^{-1}\boldsymbol z_S
    +
    \boldsymbol r_A(\boldsymbol z_S),
\end{equation}
where, by construction, the residual satisfies
\begin{equation}
    \mathbb E[
        \boldsymbol r_A(\boldsymbol z_S)
        \boldsymbol z_S^{\mathsf T}
    ]=0.
\end{equation}

Using this decomposition and the law of total covariance, we can express the correlations between $A$ and $B$ as
\begin{align}
    C_{AB}
    =
    C_{AS}C_{SS}^{-1}C_{SB}+
    \mathbb E[
        \operatorname{Cov}
        (\boldsymbol z_A,\boldsymbol z_B
        \mid\boldsymbol z_S)
    ]+
    \mathbb E[
        \boldsymbol r_A(\boldsymbol z_S)
        \boldsymbol r_B(\boldsymbol z_S)^{\mathsf T}
    ].
    \label{eq:conditional_reconstruction_error}
\end{align}
The last two terms determine the error incurred when reconstructing $C_{AB}$ through Eq.~\eqref{eq:separator_completion}. The first of these accounts for correlations between $A$ and $B$ that remain even when the configuration of the spins in $S$ is known, while the second accounts for correlations arising from the nonlinear dependence of the conditional means on these spins.

Hence, if the spins in $A$ and $B$ are conditionally independent given those in $S$, and their conditional means are linear functions of $\boldsymbol z_S$, Eq.~\eqref{eq:separator_completion} becomes exact. Interestingly, for spin-flip-symmetric distributions, the conditional means are odd functions of the separator spins and are thus necessarily linear when $|S|\leq 2$. For larger intersections, conditional independence alone is no longer sufficient, as higher-order products of the separator spins can contribute to the conditional means.

\paragraph{Covariance completion.}
\label{app:covariance_completion}

Another way to motivate inverse OC-CCS is through the problem of covariance matrix completion. Given a collection $\mathcal C$ of regions and their corresponding correlation matrices $C_R$, there may be many positive-definite matrices that reproduce the known correlations. One can select a particular completion by maximizing the determinant,
\begin{equation}
    C_\star
    =
    \underset{X\succ0}{\arg\max}\ \log\det X,
    \qquad
    X_{RR}=C_R
    \quad (R\in\mathcal C),
    \label{eq:maxdet_completion}
\end{equation}
where $X_{RR}$ denotes the principal submatrix of $X$ associated with region $R$. Interestingly, maximizing the determinant with respect to the unknown correlations leads to $(C_\star^{-1})_{ij}=0$ whenever spins $i$ and $j$ do not belong to a common region.

Suppose now that the regions can be arranged into a tree $\mathcal T$ such that all regions containing a given spin form a connected subtree. If the local correlation matrices are positive definite and agree on their intersections, the maximum-determinant completion exists and is unique~\cite{grone1984positive}. Moreover, its inverse can be obtained by adding the inverses of the local correlation matrices and subtracting those associated with their intersections~\cite{strang2018local},
\begin{equation}
    C_\star^{-1}
    =
    \sum_{R\in\mathcal C}
    \mathcal E_R(C_R^{-1})
    -
    \sum_{(R,R')\in E(\mathcal T)}
    \mathcal E_{S_{RR'}}(C_{S_{RR'}}^{-1}),
    \label{eq:clique_tree_inverse}
\end{equation}
where $S_{RR'}=R\cap R'$ denotes the intersection of two regions connected by an edge of $\mathcal T$. Hence, the maximum-determinant completion can be obtained by performing inclusion--exclusion in the inverse representation.

In inverse OC-CCS, we employ this idea for more general collections of overlapping coherent cores. In particular, the cores need not admit a tree structure of the form described above, and their independent evolutions can yield different correlations on their intersections. The reconstruction is therefore approximate, even when the local correlation matrices are positive definite. Furthermore, positive definiteness of the reconstructed matrix does not by itself guarantee that its entries describe physically realizable correlations between binary spins.

\subsection{Comparison of the nonlinear reconstructions}

To understand how the inverse and logarithmic reconstructions recover correlations beyond those obtained with the linear reconstruction, let us consider the limit of weakly correlated spins. To this end, we write $C_R=I_R+\eta A_R$, where $A_R$ is a symmetric matrix with zero diagonal and $\eta$ controls the magnitude of the correlations. We introduce the matrices
\begin{equation}
    A=\sum_R w_R\mathcal E_R(A_R),
    \qquad
    B_2=\sum_R w_R\mathcal E_R(A_R^2).
\end{equation}
Note that while $B_2$ is obtained by squaring each local matrix before combining them, $A^2$ also contains products between matrix elements associated with different coherent cores.

For sufficiently small $|\eta|$, all local correlation matrices are positive definite and we can expand their inverses and logarithms around the identity. Using $\sum_R w_R\mathcal E_R(I_R)=I$, we obtain
\begin{align}
    L&=\eta A-\tfrac12\eta^2 B_2+O(\eta^3),
    \qquad e^L=I+\eta A+\tfrac12\eta^2(A^2-B_2)+O(\eta^3),\\
    K&=I-\eta A+\eta^2 B_2+O(\eta^3),\qquad
    K^{-1}=I+\eta A+\eta^2(A^2-B_2)+O(\eta^3).
\end{align}
Since $A$ has zero diagonal, the subsequent normalization of the diagonal entries does not modify the off-diagonal elements through second order in $\eta$. Comparing these expressions with the linear reconstruction $\widehat C_{\rm dir}=I+\eta A$, we see that all three techniques agree to first order in $\eta$, with the differences arising at second and higher orders.

In particular, consider two spins $i$ and $j$ that do not belong to a common coherent core. By construction, $A_{ij}=(B_2)_{ij}=0$. However, $(A^2)_{ij}=\sum_k A_{ik}A_{kj}$ can be nonzero, as an intermediate spin $k$ can share a core with each of the two spins. Hence, both nonlinear techniques can account for correlations mediated by the overlaps between coherent cores, with the inverse reconstruction yielding a contribution twice as large as that of the logarithmic reconstruction at second order in $\eta$. While this expansion illustrates how the two techniques differ in the limit of weak correlations, their relative accuracy in general depends on the higher-order contributions and on the correlations obtained from the local evolutions.

\subsection{Inclusion--exclusion}

We now discuss how enlarging the coherent cores allows us to systematically incorporate additional contributions to the reconstructed correlation matrix. To treat the three reconstruction techniques on the same footing, we introduce a matrix-valued function $\Phi(R)$ defined on subsets of the lattice, with $\Phi(\varnothing)=0$. For the linear, inverse and logarithmic reconstructions, we take $\Phi(R)$ to be $\mathcal E_R(C_R)$, $\mathcal E_R(C_R^{-1})$ and $\mathcal E_R(\log C_R)$, respectively, assuming positive definiteness whenever the inverse or logarithm is required.

For each subset $S\subseteq V$, we define the M\"obius increment
\begin{equation}
    \Delta(S)
    =
    \sum_{R\subseteq S}
    (-1)^{|S|-|R|}
    \Phi(R).
    \label{eq:connected_matrix_increment}
\end{equation}
Intuitively, $\Delta(S)$ accounts for the contribution of region $S$ that has not already been included through its proper subsets. Summing these increments over all subsets of the lattice, we recover
\begin{equation}
    \Phi(V)
    =
    \sum_{S\subseteq V}
    \Delta(S).
    \label{eq:full_matrix_cluster_expansion}
\end{equation}

Of course, evaluating all the terms in Eq.~\eqref{eq:full_matrix_cluster_expansion} would require calculations on regions of arbitrary size. Instead, within OC-CCS, we retain the contributions associated with subsets that are entirely contained in at least one coherent core. Denoting the collection of these subsets by $\mathcal K_q$, and assuming that $\mathcal R_q$ is closed under nonempty intersections, M\"obius inversion and inclusion--exclusion yield
\begin{equation}
    \sum_{R\in\mathcal R_q}w_R\Phi(R)
    =
    \sum_{S\in\mathcal K_q}\Delta(S).
\end{equation}
Hence, the inclusion--exclusion procedure employed in OC-CCS can be understood as retaining a subset of the terms in the expansion of Eq.~\eqref{eq:full_matrix_cluster_expansion}. By enlarging a nested collection of coherent cores, while keeping the definition of $\Phi(R)$ fixed, we incorporate additional terms in this expansion. Since the contributions of different increments can partially cancel, however, the accuracy of the reconstruction need not improve monotonically.

Finally, when the entire lattice $V$ is included as a coherent core, Eq.~\eqref{eq:oc_region_weights} gives $w_V=1$, with all other weights vanishing. Assuming exact initial-state preparation and evolution, and positive definiteness of $C_V$ for the nonlinear techniques, all three reconstructions recover the exact correlation matrix,
\begin{equation}
    \widehat C_{\rm dir}
    =
    \widehat C_{\rm inv}
    =
    \widehat C_{\log}
    =
    C(t).
    \label{eq:oc_exact_limit}
\end{equation}
    \section{Numerical implementation}
\label{app:implementation}

\subsection{Overlapping-core calculations}

On the cylinder, we consider all rectangular regions of height $h_R$ and width $b_R$ satisfying $h_Rb_R\leq q$, including those wrapping around the periodic boundary. On the diamond cubic lattice, we use the $5\times2\times5$ ordering of the sites and consider rectangles along the two outer indices, retaining both sites along the middle index, such that $2h_Rb_R\leq q$. Finally, on the dimerized cubic lattice, we consider axis-aligned boxes of complete dimers, including those crossing the periodic boundary. For $q=20$, the largest such box contains 18 spins. In all cases, each distinct region is counted once.

We obtain the weights of the regions by applying Eq.~\eqref{eq:oc_region_weights}, starting with the largest cores. Note that on the cylinder, the intersection of two rectangles can consist of disconnected regions. For the cores employed at 2 and 7~ns in the main text, these regions share neither a direct interaction nor a common boundary spin retained in the conditional bath. Their quantum dynamics therefore factorize. Moreover, since spin-reversal symmetry ensures that $\langle Z_i\rangle=0$, the correlation matrix of the intersection is the direct sum of those of its components. As both the inverse and matrix logarithm preserve this structure, we can absorb the weights of disconnected intersections into those of their components, recovering the coefficients obtained by restricting the recursion to rectangles. For the $q=22$ refinement, we retain the full intersection expansion and separate components only when their one-step neighborhoods are disjoint.

To prepare the initial state of each core, we start from the state polarized along $+X$ and iteratively solve the ground-state equation of the Hamiltonian internal to the core in the transverse-field basis. On the CPU, we employ a convergence tolerance of $10^{-13}$ and at most twelve iterations. On the GPU, we omit amplitudes below $10^{-12}$ when applying the interaction term, employ a tolerance of $10^{-12}$ and allow up to twenty iterations. We also exploit spin-reversal symmetry on the GPU to reduce the number of amplitudes propagated to $2^{|R|-1}$.

For the real-time evolution, we employ a symmetric product formula in which the single-spin flips are applied in opposite orders before and after the diagonal evolution. We propagate the amplitudes in double precision on the CPU and single precision on the GPU. The calculations at 2~ns are performed entirely on the CPU, while at 7 and 20~ns on the cylinder, regions containing at least 15 and 18 spins, respectively, are assigned to the GPU. For both cubic lattices, this threshold is 14 spins.

For the inverse reconstruction, we require both the local correlation matrices and the reconstructed kernel to be positive definite, without introducing any spectral shift. For the logarithmic reconstruction, we evaluate the matrix logarithms and exponential through spectral decompositions in double precision, independently verifying the result with a matrix exponential routine. No spectral clipping is employed, and we retain the results of the linear reconstruction even when they are indefinite. The parameters of the local evolutions are summarized in Table~\ref{tab:oc_settings}, with the corresponding numbers of regions with nonzero weights being 693, 781, 781, 89 and 186 per disorder realization.

\begin{table*}[t]
\centering
\begin{ruledtabular}
\begin{tabular}{lrrlrr}
Lattice & $t_a$ (ns) & $q$ & Bath & $\delta t$ (ns) & Realizations \\
\hline
Cylinder & 2 & 16 & Isolated & 0.005 & 20 \\
Cylinder & 7 & 20 & Conditional & 0.005 & 20 \\
Cylinder & 20 & 20 & Conditional & 0.010 & 20 \\
Diamond cubic & 20 & 24 & Conditional & 0.020 & 5 \\
Dimerized cubic & 20 & 20 (18) & Conditional & 0.010 & 20 \\
\end{tabular}
\end{ruledtabular}
\caption{Parameters of the local evolutions employed in the three OC-CCS techniques in Table~\ref{tab:benchmark_results}. For the dimerized cubic lattice, the number in parentheses denotes the largest core allowed by the geometry for the specified value of $q$.}
\label{tab:oc_settings}
\end{table*}

\subsection{Blocked MPS calculations}

In MPS-CCS, we retain the full Hilbert space of each block, working in the $X$ basis. On the cylinder, we partition each ring into three contiguous blocks of three, three and two spins, respectively. On the diamond cubic lattice, we employ sixteen blocks of three spins and one block of two spins. To select the ordering of these blocks along the MPS, we compare the weighted interaction spans $\sum_{i<j}|J_{ij}|\,|b(i)-b(j)|$, where $b(i)$ denotes the position of the block containing spin $i$. The block orderings are provided in the reproducibility archive.

\paragraph{Dimerized cubic lattice.}

The lattice consists of 27 dimers arranged on a $3\times3\times3$ cubic lattice with coordinates $(x,y,z)\in\{0,1,2\}^3$. The two spins of each dimer have labels $(a,a+27)$, where $a=x+3y+9z$. The lattice has open boundaries along $x$ and $y$ and periodic boundaries along $z$. The intra-dimer couplings have strength $-2$, while the 18 bonds along $x$ and the 18 bonds along $y$ connect the first and second spins of neighboring dimers, respectively. Each of the 27 bonds along $z$ between dimers $a$ and $b$ gives rise to two interactions, $(a,b+27)$ and $(b,a+27)$, each carrying half the signed strength of the original bond. This yields a total of $27+18+18+54=117$ interactions.

We associate a four-dimensional block with each dimer and order the blocks with $x$ varying slowest and $z$ fastest. Although the MPS has open boundaries, all physical interactions across the periodic boundary are retained. For the calculations with $\chi=32,64,128$, we employ the same block ordering, initial-state preparation, integration grid and truncation tolerance. When evaluating the correlations, we restore the original ordering of the spins.

\paragraph{Evolution and observable extraction.}

We approximate the initial ground state by evolving the state polarized along $+X$ in imaginary time for 60 steps of $0.005$~ns, keeping the fields fixed at their initial values. As discussed in the main text, we group interactions between blocks that share a common spin into a single MPO. We refer to these groups as stars and employ an integer optimization to minimize the sum of their spans along the MPS, ensuring that every interaction is included exactly once, either within a block or in a star. For the diamond cubic lattice, we preserve the input ordering of the edges. During the real-time evolution, we alternate between applying the stars in reverse and forward order, starting with the former. While the Ising interactions commute, their order of application can affect the accuracy due to the intermediate compressions.

Working in the $X$ basis allows us to exploit spin-reversal symmetry, as the parity of the number of spins with negative $X$ eigenvalues determines the symmetry sector of each block. The initial state belongs to the even sector of $\prod_i X_i$, which is preserved throughout the evolution. We perform the QR and singular-value decompositions separately in the allowed symmetry sectors, combining and sorting the singular values before truncating to the maximum bond dimension $\chi$. We discard additional singular values provided that the cumulative discarded squared weight remains below $10^{-7}$ of the total and at least one singular value is retained. Note that the restriction on $\chi$ can itself lead to a larger discarded weight. After each truncation, we normalize the retained singular values.

For annealing times of 2 and 7~ns, we employ a time step of $0.005$~ns. For the 20~ns anneal, we use time steps of $0.025$~ns up to 9~ns, $0.05$~ns between 9 and 11~ns, and $0.1$~ns thereafter. This yields 269, 941 and 424 integration intervals with nonzero transverse field at their midpoints for annealing times of 2, 7 and 20~ns, respectively. We terminate the evolution after the last nonzero transverse half step, since the remaining Ising evolution commutes with all the observables $Z_iZ_j$. The MPS amplitudes are propagated in single precision, while the normalized longitudinal spin correlations are evaluated in double precision by applying the corresponding spin flips in the $X$ basis.
\section{Numerical validation and refinement}
\label{app:results}

We verify both CCS implementations against state-vector simulations of small systems. For an isolated two-spin core, we obtain a maximum absolute correlation error of $2.13\times10^{-7}$. For MPS-CCS on eight spins with $\chi=16$, the maximum absolute error is $3.04\times10^{-5}$ without additional singular-value truncation and $3.87\times10^{-3}$ when employing the truncation tolerance of the main calculations. In both cases, the comparison is performed using the same time discretization.

\subsection{Refinement of the CCS techniques}
\label{subsec:refinement}
\label{subsec:complementarity}

\begin{figure*}[t]
    \centering
    \includegraphics[width=\textwidth]{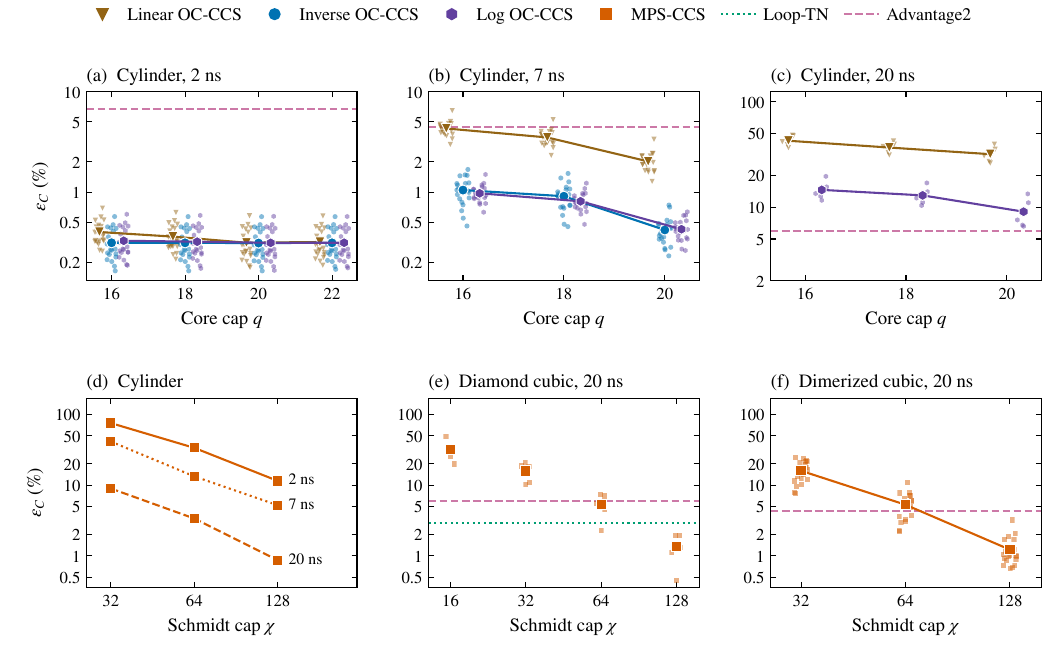}
    \caption{\textbf{Accuracy of CCS as a function of core size and bond dimension.} (a)--(c) Relative correlation error as a function of the maximum core size $q$ on the cylinder at 2, 7 and 20~ns, respectively. All calculations employ conditional baths, with time steps of $0.005$, $0.005$ and $0.010$~ns, respectively. Small horizontal offsets distinguish the reconstruction techniques at a common $q$. At 20~ns, the inverse reconstruction fails to yield a positive-definite kernel for every $q$ considered. (d)--(f) Relative correlation error of MPS-CCS as a function of the bond dimension $\chi$ on the cylinder at all three annealing times and on both cubic lattices at 20~ns. We average over disorder realizations 0--19 in (a,b,f) and 0--4 in (c,d,e). Faint symbols denote individual realizations in (a)--(c) and (e,f), while lines connect the corresponding means. Horizontal lines indicate the mean errors of ADV2 and, in (e), of Loop-TN with $\ell_{\max}=11$, evaluated over the same disorder realizations.}
    \label{fig:ccs_refinement}
\end{figure*}

In Fig.~\ref{fig:ccs_refinement}, we investigate how the accuracy of CCS improves as we increase the maximum core size $q$ in OC-CCS or the bond dimension $\chi$ in MPS-CCS. At 2~ns, the accuracy of both nonlinear reconstructions changes little beyond $q=16$, whereas at 7~ns both benefit substantially from enlarging the cores. At 20~ns, increasing $q$ improves the logarithmic reconstruction but does not restore positive definiteness of the inverse kernels for the core sizes considered. As discussed in Appendix~\ref{app:oc_ccs}, the accuracy of OC-CCS need not improve monotonically with $q$.

For MPS-CCS, we observe a systematic reduction in the mean correlation error as we increase $\chi$ over the range considered. On the dimerized cubic lattice, for instance, the mean error decreases from $16.00\%$ at $\chi=32$ to $1.23\%$ at $\chi=128$. These results further illustrate the complementary regimes in which enlarging the coherent cores or retaining quantum correlations between them is advantageous.

\subsection{Effect of the bath}
\label{app:env}

In Table~\ref{tab:baths}, we investigate the effect of the bath on the accuracy of OC-CCS for the cylinder. For a given core size and reconstruction technique, we compare the results obtained by neglecting the bath with those obtained by accounting for the response of the boundary spins as described in Appendix~\ref{app:conditional}. The time steps are $0.005$~ns at 2 and 7~ns and $0.010$~ns at 20~ns.

While at 2~ns both nonlinear reconstructions are already accurate for isolated cores, at 7~ns accounting for the bath substantially improves all three reconstruction techniques and restores positive definiteness of the inverse kernels for all twenty disorder realizations. At 20~ns, the conditional bath also improves the linear and logarithmic reconstructions, although retaining quantum correlations between the cores through MPS-CCS yields considerably more accurate predictions.

\begin{table}[t]
\centering
\begin{ruledtabular}
\begin{tabular}{rrlrrr}
$t_a$ (ns) & $q$ & Bath & Linear & Inverse & Log \\
\hline
2  & 16 & Isolated    & 1.1145  & 0.3159 & 0.3955 \\
2  & 16 & Conditional & 0.3995  & 0.3122 & 0.3268 \\
2  & 20 & Conditional & 0.3126  & 0.3102 & 0.3116 \\
\hline
7  & 20 & Isolated    & 15.5793 & --     & 3.4171 \\
7  & 20 & Conditional & 2.0201  & 0.4189 & 0.4258 \\
\hline
20 & 20 & Isolated    & 84.3262 & --     & 36.9020 \\
20 & 20 & Conditional & 28.2200 & --     & 7.9186 \\
\end{tabular}
\end{ruledtabular}
\caption{\textbf{Effect of the bath on the accuracy of OC-CCS.} Mean relative correlation errors in percent over twenty disorder realizations on the cylinder. All three reconstruction techniques employ the same local quantum evolutions within each row. Dashes indicate that the reconstructed inverse kernel is not positive definite for at least one disorder realization.}
\label{tab:baths}
\end{table}

\section{Detailed comparisons and computational resources}
\label{app:cost}

\label{app:external}
Table~\ref{tab:benchmark_results} summarizes the mean relative correlation errors obtained with CCS, the tensor-network techniques of Ref.~\cite{tindall2025dynamics}, and ADV2. For the cylinder and diamond cubic lattices, we evaluate the published tensor-network predictions against the same MPS references employed for CCS.

On the cylinder, Ref.~\cite{tindall2025dynamics} evolves the tensor network with a maximum bond dimension of 32 before truncating it to bond dimension $D$ and evaluating the correlations using boundary MPS of bond dimension $2D$. For each annealing time, we select the value of $D$ yielding the smallest mean error, namely $D=6$, 10 and 12 at 2, 7 and 20~ns, respectively. At 20~ns, MP-TN predictions are available for nineteen disorder realizations (excluding realization 3), over which MPS-CCS yields a mean error of $1.0666\%$. At 7~ns, the mean difference between the MP-TN and inverse OC-CCS errors for the same disorder realizations is $0.0178$ percentage points, with a standard error of $0.0332$ percentage points.

For the diamond cubic lattice, we consider the Loop-TN predictions obtained with bond dimension 16 and loop cutoff $\ell_{\max}=11$. For the dimerized cubic lattice, we extract the mean error from Fig.~3(c) of Ref.~\cite{tindall2025dynamics} (arXiv version 4), corresponding to bond dimension 8 and $\ell_{\max}=7$.

\begin{table*}[t]
\centering
\small
\setlength{\tabcolsep}{3pt}
\begin{ruledtabular}
\begin{tabular}{lrrrrrrrrrrr}
Lattice & $N$ & $t_a$ (ns) & $\chi_{\rm ref}$ & $q$ & Linear & Inverse & Log & $n_+/n$ & MPS-CCS & TN & ADV2 \\
\hline
Cylinder & 64 & 2 & 1024 & 16 & 1.1145 & 0.3159 & \textbf{0.3955} & 20/20 & $11.5026^{a}$ & 0.3455 & 6.7617 \\
Cylinder & 64 & 7 & 1024 & 20 & 2.0201 & 0.4189 & \textbf{0.4258} & 20/20 & $5.2161^{a}$ & 0.4367 & 4.4408 \\
Cylinder & 64 & 20 & 724 & 20 & 28.2200 & -- & 7.9186 & 0/20 & \textbf{1.0469} & $3.9831^{b}$ & 6.0643 \\
Diamond cubic & 50 & 20 & 1024 & 24 & $28.8083^{a}$ & -- & $9.1018^{a}$ & 0/5 & \textbf{1.6679} & 3.1122 & 6.7767 \\
Dimerized cubic & 54 & 20 & 724 & 20 & 52.4076 & -- & 33.2371 & 1/20 & \textbf{1.2268} & $\simeq 4.75$ & 4.2715 \\
\end{tabular}
\end{ruledtabular}
\caption{\textbf{Accuracy of CCS across the five benchmarks.} Mean relative correlation errors in percent. The three OC-CCS techniques employ the same local evolutions within each row, while MPS-CCS employs $\chi=128$. The ratio $n_+/n$ denotes the fraction of disorder realizations for which the inverse kernel is positive definite, with the mean inverse error reported only when $n_+=n$. The TN column gives the best available mean errors of MP-TN or Loop-TN from Ref.~\cite{tindall2025dynamics}, with the dimerized cubic value extracted from Fig.~3(c) therein. All means are taken over twenty disorder realizations, except those marked $a$ (realizations 0--4) and $b$ (nineteen realizations, excluding realization 3). Bold entries denote the CCS results highlighted in the abstract.}
\label{tab:benchmark_results}
\end{table*}

Table~\ref{tab:seed0_resources} provides the computational times and memory requirements corresponding to Fig.~\ref{fig:wall}. All calculations were performed on a single laptop equipped with an Intel Core Ultra 7 265H processor and an NVIDIA RTX 500 Ada Generation Laptop GPU. We employ six workers for OC-CCS and restrict the numerical libraries to one thread per worker for MPS-CCS.

The reported wall times include initial-state preparation, quantum evolution and evaluation of all longitudinal spin correlations, including their reconstruction in OC-CCS. For MPS-CCS, we exclude compilation, warm-up, construction of the diamond cubic partition and evaluation of the error. File access and output are additionally included in the diamond cubic calculations at $\chi=16$ and 64. For OC-CCS at 7~ns, we exclude the preparation of the coherent regions and GPU kernels, while inversion and normalization are included in the reported time but were not timed separately. Several independent processes shared the laptop during these calculations. We report peak host memory usage, as peak GPU memory was not recorded.

\begin{table*}[t]
\centering
\small
\setlength{\tabcolsep}{4pt}
\begin{ruledtabular}
\begin{tabular}{lrllrrrr}
Lattice & $t_a$ (ns) & Method & Parameter & Error & Wall time & CPU time & Host memory \\
\hline
Cylinder & 2 & Inverse OC-CCS & $q=16$ & 0.263 & 9.01 & 42.77 & 423.3 \\
Cylinder & 2 & MPS-CCS & $\chi=32$ & 61.592 & 42.95 & 42.08 & 221.3 \\
Cylinder & 2 & MPS-CCS & $\chi=64$ & 29.458 & 251.86 & 222.44 & 262.4 \\
Cylinder & 2 & MPS-CCS & $\chi=128$ & 11.267 & 1663.64 & 1250.33 & 370.6 \\
\hline
Cylinder & 7 & Inverse OC-CCS & $q=20$ & 0.274 & 15.72 & 28.31 & -- \\
Cylinder & 7 & MPS-CCS & $\chi=32$ & 35.669 & 178.79 & 155.64 & 220.8 \\
Cylinder & 7 & MPS-CCS & $\chi=64$ & 12.789 & 580.51 & 543.22 & 262.5 \\
Cylinder & 7 & MPS-CCS & $\chi=128$ & 4.919 & 5814.35 & 4523.45 & 530.5 \\
\hline
Cylinder & 20 & MPS-CCS & $\chi=32$ & 8.596 & 89.63 & 76.98 & 220.0 \\
Cylinder & 20 & MPS-CCS & $\chi=64$ & 3.327 & 313.39 & 282.47 & 262.9 \\
Cylinder & 20 & MPS-CCS & $\chi=128$ & 0.672 & 2136.20 & 1581.16 & 302.8 \\
\hline
Diamond cubic & 20 & MPS-CCS & $\chi=16$ & 25.412 & 8.22 & 8.08 & 193.4 \\
Diamond cubic & 20 & MPS-CCS & $\chi=32$ & 10.323 & 57.48 & 55.53 & 211.2 \\
Diamond cubic & 20 & MPS-CCS & $\chi=64$ & 2.284 & 123.06 & 120.84 & 222.4 \\
Diamond cubic & 20 & MPS-CCS & $\chi=128$ & 0.456 & 1895.95 & 1415.02 & 318.3 \\
\hline
Dimerized cubic & 20 & MPS-CCS & $\chi=32$ & 12.397 & 96.86 & 76.05 & 482.0 \\
Dimerized cubic & 20 & MPS-CCS & $\chi=64$ & 3.025 & 335.54 & 285.17 & 240.2 \\
Dimerized cubic & 20 & MPS-CCS & $\chi=128$ & 1.032 & 1313.70 & 1277.03 & 341.2 \\
\end{tabular}
\end{ruledtabular}
\caption{\textbf{Computational cost of CCS.} Relative correlation errors (in percent), wall and process CPU times (in seconds), and peak host memory usage (in MiB) required to compute all longitudinal spin correlations for disorder realization 0 of each benchmark. A dash denotes an unavailable measurement.}
\label{tab:seed0_resources}
\end{table*}

\label{app:external_cost}
For comparison, Ref.~\cite{tindall2025dynamics} reports a mean evolution time of 53~min on an Intel Xeon Gold 6244 CPU and an additional 7.3~s per correlation on an NVIDIA RTX A6000 GPU for the 50-spin diamond cubic lattice at 20~ns. Extrapolating these timings to the sequential evaluation of all 1225 correlations gives approximately 202~min, compared to 31.6~min for our representative MPS-CCS calculation with $\chi=128$. Note that the timings of Ref.~\cite{tindall2025dynamics} correspond to $\chi_{\mathrm{BP}}=\chi=16$ and $\ell_{\max}=6$, while our accuracy comparison employs their results at $\ell_{\max}=11$. The computational cost at the latter cutoff is not reported, and the estimated speedup thus compares calculations performed with different numerical parameters and hardware.
\section{Correlation predictions and reference sensitivity}
\label{app:correlation_vectore}
\label{app:correlation_residuals}

\begin{figure}[t]
    \centering
    \includegraphics[width=\textwidth,height=0.66\textheight,keepaspectratio]{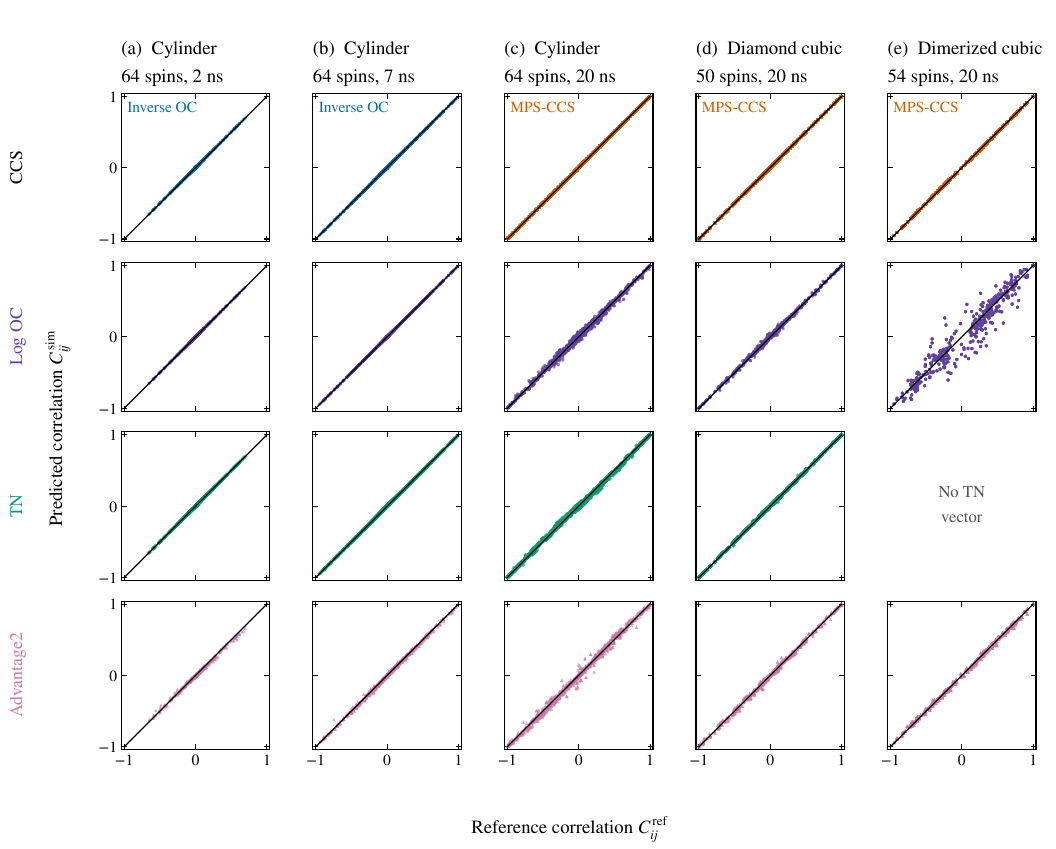}
    \caption{\textbf{Accuracy of individual spin correlations.} Each point compares the correlation of a pair of spins with its corresponding MPS reference value for disorder realization 0. Columns (a)--(c) correspond to the cylinder at 2, 7 and 20~ns, respectively, and columns (d,e) to the diamond cubic and dimerized cubic lattices at 20~ns. The first row shows inverse OC-CCS at 2 and 7~ns and MPS-CCS with $\chi=128$ at 20~ns. The subsequent rows show logarithmic OC-CCS, the tensor-network predictions of Ref.~\cite{tindall2025dynamics} where available, and ADV2. The diagonal corresponds to perfect agreement with the reference.}
    \label{fig:correlation_predictions}
\end{figure}

In Fig.~\ref{fig:correlation_predictions}, we compare the individual longitudinal spin correlations obtained with CCS, the tensor-network simulations of Ref.~\cite{tindall2025dynamics}, and ADV2 against the MPS reference of Ref.~\cite{king2025beyond} for a representative disorder realization of each benchmark.

\paragraph{Reference bond dimension.}
\label{app:reference_rank}

We also investigate how the reported errors depend on the bond dimension of the MPS reference. On the cylinder at 2 and 7~ns, increasing $\chi_{\rm ref}$ from 724 to 1024 reduces the mean error of inverse OC-CCS from $0.9720\%$ to $0.3159\%$ and from $0.5670\%$ to $0.4189\%$, respectively. We observe a similar behavior for logarithmic OC-CCS and MP-TN. At 20~ns, the published reference correlations for the cylinder coincide for $\chi_{\rm ref}=512$ and 724, preventing us from assessing their convergence through this comparison. On the dimerized cubic lattice, MPS-CCS outperforms ADV2 for all twenty disorder realizations regardless of which of the two reference bond dimensions is employed. Throughout this work, the reported errors thus quantify the agreement with finite-bond-dimension MPS reference calculations rather than with the exact quantum dynamics.

\paragraph{Physical consistency.}
\label{app:triplet_slack}

Recall that a positive-definite correlation matrix need not describe a physically realizable set of binary-spin correlations. To investigate this property of the OC-CCS reconstructions, we employ the inequalities
\begin{equation}
    1+aC_{ij}+bC_{jk}+abC_{ik}\geq0,
    \qquad a,b\in\{-1,1\},
    \label{eq:triplet_constraint}
\end{equation}
which follow from the nonnegativity of $\langle(1+aZ_iZ_j)(1+bZ_jZ_k)\rangle$ and must hold for every triple of distinct spins. Taking $10^{-10}$ as our numerical tolerance, we find that all OC-CCS reconstructions satisfy these inequalities at 2~ns. At 7~ns, violations occur in five, two and three disorder realizations for the linear, inverse and logarithmic reconstructions, respectively. These violations become more pronounced at 20~ns, even though the logarithmic reconstruction preserves positive definiteness. In contrast, since MPS-CCS evaluates all correlations with respect to a common quantum state, the inequalities are satisfied within numerical tolerance for all 70 calculations considered.

\end{document}